# Beyond the virtual-battery analogy: Networked workload inventory and the duration-dependent grid value of spatiotemporal data-centre flexibility

Fei Li[*1], Hong Liu[2], Hailiang Luo[2], Ziyong Li[2], Li Zhu[2], Haichao Liu[2], Yuqi Shi[*2]

[1] School of Economics and Management, Beijing University of Posts and Telecommunications, Beijing 100876, China

[2] China Mobile Group Design Institute Co., Ltd., Beijing 100080, China

Correspondence: emlifei@bupt.edu.cn; shiyuqi@zju.edu.cn

## Abstract

Computing queues are often treated as virtual batteries, although unfinished work is a service obligation rather than conserved electrical energy. We formulate migratable data-centre load as a networked inventory with cumulative admission-completion constraints, dynamic power usage effectiveness, migration friction and co-optimized regional dispatch. In 100 controlled realizations, joint spatiotemporal scheduling reduces grid operating cost by 7.00% (bootstrap 95% interval 6.94-7.05%), emissions by 6.09%, and curtailment by 53.0%. A trace-informed replay using Alibaba workloads and RTS-GMLC profiles across 52 non-overlapping windows reduces the operating objective by 0.85% (0.71-0.99%) and curtailment by 19.0%, while the facility-energy interval crosses zero. At 90% empirical coverage, ex-ante upward capacity declines from 14.69 MW at 1 h to 4.53 MW at 24 h, whereas downward firm capacity is zero. A separate diagnostic shows that selecting events after observing the response inflates apparent 1-h capacity by 32.56 MW upward and 203.77 MW downward. Moreover, a scalar-queue commitment overstates controlled 12-h capacity by 6.65 MW, with 13.6% nondeliverable energy; the state-of-charge abstraction also incurs 6.53% mean absolute energy drift. These results show that flexibility value is governed jointly by service stock, grid conditions and causal eligibility, and that impressive ex-post responses can disappear under reliability-oriented accreditation. Computing flexibility must therefore be accredited by direction, duration, location, baseline and recovery, not by a single battery rating.

# Nomenclature

| Category | Symbol | Definition | Unit |
| --- | --- | --- | --- |
| Sets/indices | o, s | Task origin and execution site | — |
| Sets/indices | k | Deadline or service class | — |
| Sets/indices | t, d | Hourly interval and product duration | h |
| Workload | a / A | Hourly / cumulative admitted workload | MWh-eq |
| Workload | x | Work executed by origin, site, class and hour | MWh-eq |
| Workload | Q | Outstanding service inventory (backlog) | MWh-eq |
| Workload | D | Maximum completion delay | h |
| Workload | U | Site service capacity | MW-eq |
| Network | B | Directional workload-transfer capacity | MW-eq |
| Network | κ | Data intensity per unit of migrated work | GB/MWh-eq |
| Facility | PUE | Power usage effectiveness | — |
| Facility | η | IT execution efficiency | work/MWh |
| Facility | PDC | Total data-centre electrical demand | MW |
| Facility | PNF | Non-flexible facility demand | MW |
| Facility | emig | Migration electricity coefficient | MWh/MWh-eq |
| Grid | g | Dispatchable generation | MW |
| Grid | r | Used renewable generation | MW |
| Grid | f | Interregional power flow | MW |
| Grid | L | Non-data-centre system demand | MW |
| Grid | R | Available renewable generation | MW |
| Economics | cgen | Fuel-based marginal generation cost | EUR/MWh |
| Economics | cCO2 | Carbon price | EUR/tCO2 |
| Economics | ccurt | Renewable-curtailment penalty | EUR/MWh |
| Economics | cmig | Migration-management cost | EUR/MWh-eq |
| Grid interface | PV | Rigid-baseline minus scheduled power | MW |
| Grid interface | EV | Cumulative baseline-relative energy account | MWh |
| Accreditation | F↑(d), F↓(d) | Upward/downward capacity at duration d | MW |
| Statistics | γ | Empirical cross-window coverage | — |
| Statistics | CI95 | Finite-sample bootstrap interval | reported unit |

# 1. Introduction

Electricity demand from data centres is moving from a peripheral efficiency issue to a material power-system planning problem. Cloud services and artificial intelligence are increasing both the magnitude and concentration of new loads, while facility-level energy modelling remains essential for translating computing activity into electricity demand [1-4]. Wind and solar integration simultaneously raises the value of flexibility across locations and time scales [5,20,21]. China's national integrated computing-power network and East Data West Computing policy make this spatial coupling especially salient, while not themselves validating any numerical assumption used here [56,57]. Treating every megawatt of computing demand as rigid can therefore overstate infrastructure requirements and forgo a potentially valuable demand-side resource [5,30,31].

The flexibility is rooted in the distinction between interactive and delay-tolerant computation. Online services usually have millisecond-to-second latency requirements and little scheduling freedom. Batch analytics, data processing, scientific computing and parts of machine-learning training can instead be delayed within a completion window, accelerated, checkpointed or routed to another data centre. Earlier research used electricity-price variation [6-8], geographical load balancing [7,9], carbon-aware signals [10-16], and deadline-aware scheduling or grid-service formulations [52-55]. These studies establish that computation is not intrinsically tied to its original hour or site, but they also show why service deadlines must remain explicit.

A parallel literature develops battery-like abstractions for thermostatically controlled and other electric loads [17-19], defines operational flexibility [20,21], and represents aggregate feasible sets through virtual batteries, polytopes or graphical envelopes [22,23,47-51]. These abstractions give system operators familiar quantities such as power, energy capacity and state of charge. Computing is different: a queue contains unfinished service obligations; new tasks arrive exogenously; and executing identical work at different sites or hours can change its electrical energy through PUE, server efficiency and transfer overhead. A scalar queue bound also need not preserve the age distribution required to meet every deadline. Aggregate power-energy feasibility can therefore overstate task-level deliverability.

Three additional gaps limit grid relevance. First, many studies optimize against exogenous prices or average carbon intensity without representing endogenous dispatch, curtailment and network consequences; the emissions effect can even change sign [24,25,30]. Second, single-day evidence cannot separate structural mechanisms from favorable profiles. Third, a peak reduction or single equivalent power value does not establish capacity value: resource-adequacy methods distinguish probability-weighted capacity value from deterministic empirical accreditation, while energy-limited resources require duration-specific treatment [42-46].

This study replaces the literal battery analogy with a networked workload-inventory model coupled to regional dispatch. Cumulative admission-completion inequalities guarantee each deadline class; a facility map represents dynamic PUE, location-dependent execution energy and migration friction; and co-optimization makes cost, emissions and curtailment system outcomes. Evidence is deliberately layered: 100 controlled realizations identify mechanisms, 52 non-overlapping Alibaba/RTS-GMLC windows test trace-informed robustness, and explicit state-of-charge and scalar-queue benchmarks are replayed through the true cumulative deadlines [34,35]. The result is an auditable bridge between cloud scheduling and grid-flexibility assessment, with clear separation between empirical coverage and probabilistic capacity value.

## 2. Conceptual framework

### 2.1. Workload inventory is service debt, not stored electricity

Figure 1 separates four objects that are frequently conflated. Users create exogenous service obligations. A scheduler can hold those obligations in a queue, route them through a network of eligible sites and decide when to execute them. Facility physics converts execution into electrical demand, and the grid dispatches generation and transmission to serve that demand. Only the last interface is visible to the power system. The internal inventory is measured in work units and is discharged by completing service, not by injecting electricity.

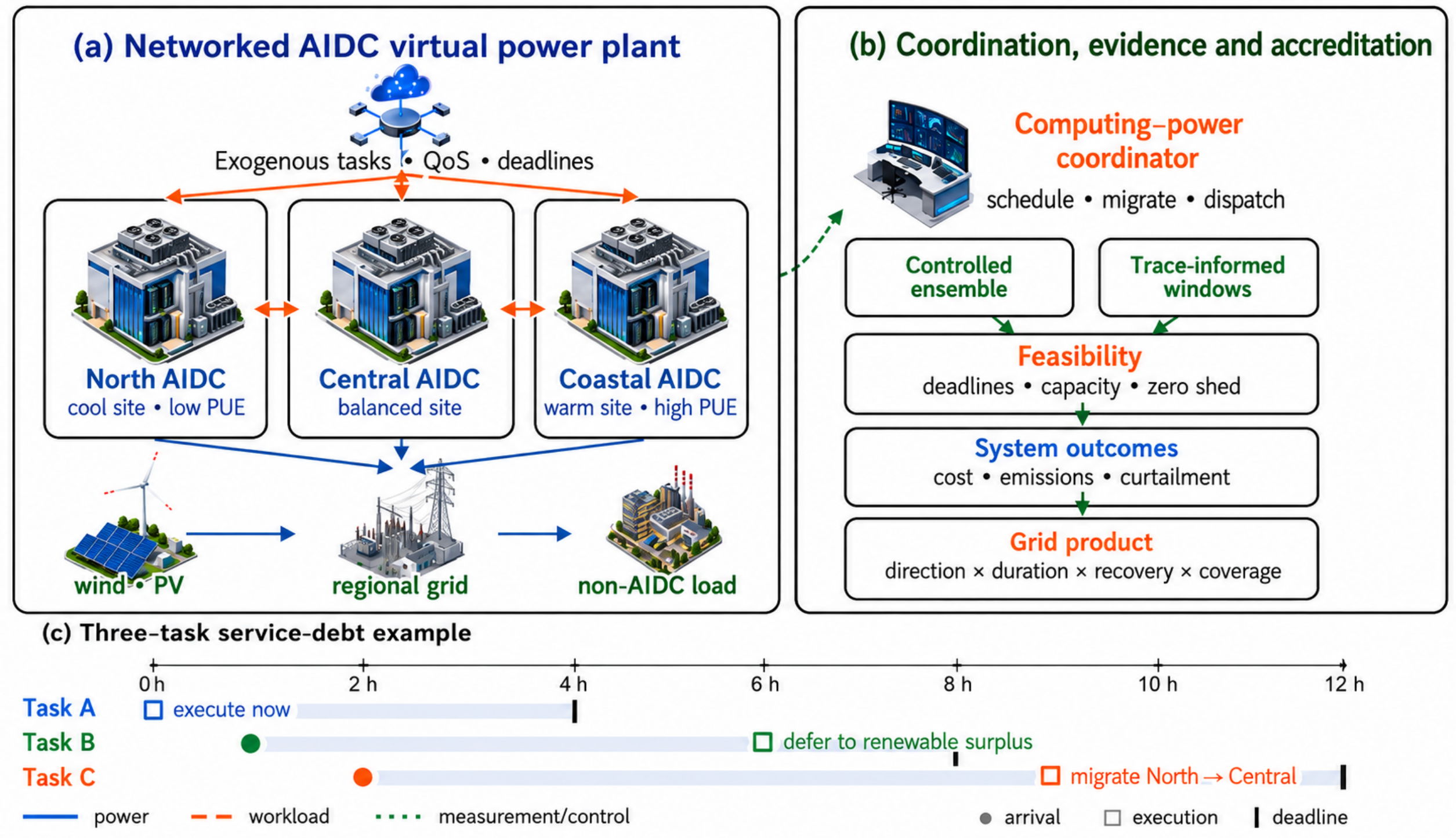

Figure 1. Networked workload inventory and its grid-facing representation. Backlog is unfinished service debt. Virtual power is defined relative to an explicit rigid baseline; its cumulative integral is not a conserved physical state when execution energy or migration overhead varies.

**Table 1.** Physical storage and migratable workload inventory are analogous at the grid interface but not identical internally.

| Property | Physical storage | Networked workload inventory |
| --- | --- | --- |
| State variable | Electrochemical/thermal energy | Unfinished computational work |
| Inflow | Controllable charging in most models | Exogenous task admission |
| Outflow | Electrical discharge or thermal release | Task execution |
| Conservation | Energy balance with physical losses | Work balance; electricity per work may vary |
| Capacity | Hardware/thermal limit | Deadline, site capacity, eligibility and bandwidth |
| Recovery | Recharge after discharge | Rebound execution before deadlines |
| Grid product | Power and energy rating | Direction-duration-location-recovery profile |

Table 1 makes the internal boundary explicit. Proposition 1 (non-conservation of the virtual-energy account). If all admitted work is completed, the time integral of baseline-relative power equals the difference between baseline and scheduled electrical energy, including differences in PUE, execution efficiency and migration energy. It is zero only under restrictive conditions: identical electrical energy per work unit at every feasible time and site, zero migration energy, and equal non-flexible demand. Therefore the cumulative account EV is not a physical state of charge. A proof is provided in Supplementary Note S1.

### 2.2. A baseline-relative grid interface

A rigid baseline is required to translate service scheduling into a grid-facing deviation. In this study, the baseline executes every flexible task at its origin in the hour of arrival. Other baselines are possible, but they must be declared before dispatch, evaluated for predictive error and protected against gaming. The scheduled demand reduction is interpreted as upward flexibility from the perspective of the power system; an increase is downward flexibility. Settlement and verification therefore require workload-admission logs, facility meters and a reproducible baseline rule, consistent with established demand-response baseline and measurement-and-verification practice [36-41].

$$P_t^V = P_t^0 - P_t \tag{1}$$

$$E_t^V = \sum_{\tau=1}^{t} P_\tau^V \, \Delta t \tag{2}$$

A single maximum value of PV is insufficient for market participation. A 50-MW deviation sustainable for one hour is not equivalent to 50 MW for eight hours, and a delayed workload must eventually be recovered before its deadline. We therefore report an ex-post realized service-duration profile, computed as the largest moving-average deviation over each duration d. It measures what the optimized schedule actually delivered relative to rigid operation; it is not represented as a guaranteed reserve envelope without an additional commitment and recovery optimization.

$$\begin{aligned} F^{\uparrow}(d) &= \max_{t_0} \frac{1}{d} \sum_{t=t_0}^{t_0+d-1} (P_t^0 - P_t), \\ F^{\downarrow}(d) &= \max_{t_0} \frac{1}{d} \sum_{t=t_0}^{t_0+d-1} (P_t - P_t^0). \end{aligned} \tag{3}$$

## 3. Deadline-aware computing and power-system model

### 3.1. Cumulative workload constraints

Let o denote the origin at which work is admitted, s the execution site, k a deadline class and t an hourly interval. The decision variable xoskt is the work executed at site s in hour t. Tracking origin separately from execution site retains data-sovereignty and routing information after migration. Cumulative executed work is defined by Eq. (4).

$$C_{o,k,t}^{x} = \sum_{\tau=1}^{t} \sum_{s \in \mathcal{S}} x_{o,s,k,\tau} \tag{4}$$

Let Aokt be cumulative admitted work. The upper inequality in Eq. (5) prevents execution before admission. The lower inequality requires all work admitted no later than t-Dk to have completed by t. Unlike a scalar backlog cap, this pair directly guarantees the maximum delay for every aggregate deadline class. Individual-job guarantees can be recovered by defining finer cohorts.

$$A_{o,k,t-D_k} \le C^{x}_{o,k,t} \le A_{o,k,t} \tag{5}$$

Execution is limited by site service capacity, while migrated work is limited by directional network capacity weighted by its data intensity dk. Eligibility bounds set x to zero for site-class combinations that violate latency, privacy, software or accelerator constraints.

$$\sum_{o \in \mathcal{O}} \sum_{k \in \mathcal{K}} x_{o,s,k,t} \le U_{s,t} \tag{6}$$

$$\sum_{k \in \mathcal{K}} d_k \, x_{o,s,k,t} \le B_{o,s,t} \qquad (o \ne s) \tag{7}$$

The cumulative formulation avoids the terminal artifact produced by forcing an arbitrary queue state at the end of a single day. The optimization horizon contains 24-h warm-up and look-ahead buffers; results are reported only for the central 72 h. No new work is admitted in the final buffer, ensuring completion without contaminating the evaluation interval.

## 3.2. Facility electricity mapping

Facility demand comprises non-flexible online and infrastructure demand, flexible IT execution scaled by time-varying PUE, and additional electricity associated with checkpointing, serialization and data transfer. PUE is used as a facility-level boundary metric rather than a server-efficiency metric [26]. The migration term is assigned to the execution site in the test system; allocating it across source, network and destination does not change system energy when all regions are modeled.

$$\begin{aligned} P^{\mathrm{DC}}_{s,t} = P^{\mathrm{nf}}_{s,t} + \mathrm{PUE}_{s,t} \sum_{o,k} e^{\mathrm{IT}}_{s} \, x_{o,s,k,t} \\ + \sum_{o \ne s,k} e^{\mathrm{mig}}_{o,s,k} \, x_{o,s,k,t}. \end{aligned} \tag{8}$$

This linear map is intentionally transparent. It captures first-order interactions required to test the inventory concept, but it does not replace detailed power provisioning, virtual-machine consolidation or packet-level facility simulation [27-29]. Piecewise-linear IT power, cooling thermal inertia and UPS operation can be appended without changing the cumulative deadline structure.

## 3.3. Regional power-system coupling

Each region balances dispatchable generation, used renewable power and net imports against non-data-centre demand and facility demand. A transport network represents interregional capacity. Dispatchable blocks have capacity and symmetric ramp limits; renewable use is bounded by hourly availability. This formulation makes curtailment and marginal emissions endogenous to workload decisions.

$$\sum_{b} g_{s,b,t} + r_{s,t} + \sum_{\ell \in \delta^{-}(s)} f_{\ell,t} - \sum_{\ell \in \delta^{+}(s)} f_{\ell,t} = L_{s,t} + P^{\mathrm{DC}}_{s,t} \tag{9}$$

$$\begin{aligned} 0 \le g_{s,b,t} \le \overline{G}_{s,b}, |g_{s,b,t} - g_{s,b,t-1}| \le R_{s,b}, \\ 0 \le r_{s,t} \le \overline{R}_{s,t}, |f_{\ell,t}| \le \overline{F}_{\ell}. \end{aligned} \tag{10}$$

## 3.4. Objective and baseline

The social-planner objective combines fuel cost, a carbon price, renewable-curtailment penalty, migration-management cost and a peak-capacity proxy. The carbon term is based on dispatched generation rather than an average exogenous intensity. To avoid conflating objective components, controlled-layer grid operating cost is defined as fuel plus carbon plus curtailment penalty; coordination cost adds migration administration, and modelled total cost adds the evaluation-window peak proxy. Migration electricity is already included in facility demand and therefore affects fuel and carbon cost; it is not duplicated in the administration term. All coefficients and accounting identities are reported in the Supplementary Information.

$$
\begin{aligned}
\min \quad \sum_t \left( C_t^{\text{gen}} + \pi^{\text{CO}_2} E_t + \pi^{\text{curt}} Q_t^{\text{curt}} + C_t^{\text{mig}} \right) \\
+ \sum_s \pi_s^{\text{peak}} P_s^{\text{peak}}.
\end{aligned}
\tag{11}
$$

Rigid operation is defined by Eq. (12). Temporal scheduling permits execution after admission but only at the origin. Spatial scheduling permits routing but requires same-hour completion. Joint scheduling permits both dimensions. A constrained joint case tightens deadlines and bandwidth while increasing migration energy and management cost.

$$
x_{o,s,k,t}^0 = a_{o,k,t} \mathbf{1}_{\{s=o\}}, \qquad P_t^0 = \sum_s P_{s,t}^{\text{DC},0}
\tag{12}
$$

Proposition 2 (feasible-set dominance). With identical parameters, the joint spatiotemporal feasible set contains the temporal-only and spatial-only feasible sets. Its optimized total objective is therefore no worse. Individual reported components, such as emissions or peak demand, need not improve monotonically because the objective trades several terms. This distinction is important when interpreting flexibility as a multi-service resource.

## 3.5. Abstraction audit and commitment replay

Two deliberately favorable aggregate abstractions are benchmarked against the deadline-aware inventory. The state-of-charge virtual battery retains only aggregate charging/discharging power and a scalar energy state bounded by a duration-scaled energy capacity. The scalar-queue model retains aggregate admitted work and aggregate completion, but discards origin-, age- and deadline-class composition. Their generic recursions are:

$$
E_{t+1} = E_t + P_t^{\text{down}} \Delta t - P_t^{\text{up}} \Delta t, \quad 0 \leq E_t \leq \bar{E}
$$

$$
Q_{t+1} = Q_t + A_t - X_t, \quad 0 \leq Q_t \leq \bar{Q}
$$

For each direction and 1, 2, 4, 8, 12 or 24-h duration, the abstraction first chooses a constant commitment. That commitment is then replayed with earliest-deadline-first execution through the original origin-by-class cumulative deadlines, site eligibility, service capacity, bandwidth, PUE and migration-energy map. The detailed comparator intentionally omits generation and transmission constraints, so its deliverable capacity is an upper bound on the full grid-coupled accreditation. Positive overstatement or deadline violation is therefore conservative evidence against the abstraction; zero capacity overstatement does not validate a schedule if the replay still misses deadlines or drifts in electrical energy.

Four outputs are recorded: committed capacity minus detailed deliverable capacity, the energy-weighted nondeliverable commitment share, cumulative deadline shortfall after replay, and absolute drift of the baseline-relative energy account. The audit is applied to 11 controlled cases (the representative case plus ten original perturbations) and the 12-window trace diagnostic. The larger 100-seed and 52-window experiments are reserved for the principal robustness estimates because the abstraction audit answers a structural, not population-frequency, question.

### 3.6. Numerical implementation

All decision variables and constraints are continuous and linear. The 120-h, three-region problem contains 4,683 variables, 4,884 inequalities and between 369 and 1,449 equalities depending on scenario. It is solved with the HiGHS linear-programming algorithms through SciPy [32,33]. Numerical checks verify exact completion, admission causality, cumulative deadlines, site capacity, bandwidth, regional power balance, ramp limits and terminal backlog. The principal controlled experiment uses 100 independent PCG64 seeds and the trace-informed experiment uses 52 deterministic non-overlapping windows; nonparametric bootstrap intervals use 2,000 resamples with fixed seed 20260828. The complete code, generated cases and tables accompany this draft.

## 4. Controlled synthetic-system evidence

### 4.1. Experimental setup and numerical verification

The purpose of the test system is to expose structural mechanisms under controlled conditions, not to claim a calibrated forecast for a specific jurisdiction. Three regions represent a cool, renewable-rich northern area, a balanced central area and a warmer coastal load centre. Regional non-data-centre demand has morning and evening peaks. Wind and solar availability vary by region and hour, with export constraints creating renewable curtailment in the rigid case. Two dispatchable generation blocks per region represent efficient and peaking supply with different costs, emissions and ramp rates.

Each region hosts non-flexible online demand and three classes of admitted flexible work. The base deadline vector is 4/12/24 h. Before stochastic noise, the declared daily PUE component spans 1.145-1.190 in the northern site, 1.235-1.310 centrally and 1.335-1.460 at the coastal site; independent Gaussian noise is then added and the complete PUE array is clipped to 1.08-1.58. The IT service capacities are 38, 42 and 47 MW-equivalent work per hour. Directional workload bandwidths range from 5.5 to 11 MW-equivalent work per hour, and the long North-Coastal route is unavailable to the short-deadline class. Migration electricity rises with data intensity and route length.

**Table 2.** Principal test-system parameters. Full hourly data and generator parameters are provided in Supplementary Tables S2-S5.

| Parameter | Value or range |
| --- | --- |
| Optimization horizon / reported window | 120 h / central 72 h |
| Regions / workload classes | 3 / 3 |
| Deadline classes | 4, 12 and 24 h |
| Site service capacity | 38, 42 and 47 MW-work h-1 |
| Declared PUE clip after noise | 1.08-1.58 |
| Directional workload bandwidth | 5.5-11 MW-work h-1 |
| Interregional grid transfer limits | 16, 52 and 62 MW |
| Carbon price / curtailment penalty | EUR 70 tCO2-1 / EUR 25 MWh-1 |
| Perturbation cases | 100 independent profile seeds |

**Table 3.** Scenario design.

| Scenario | Definition |
| --- | --- |
| Rigid | No temporal or spatial shift; execute at origin on arrival |
| Temporal | Deadline-constrained time shift; execution remains at origin |
| Spatial | Same-hour routing across eligible sites; no deferral |
| Spatiotemporal | Joint deadline-constrained time and site optimization |
| Constrained-ST | Deadlines 2/6/12 h, 55% bandwidth, 1.8x transfer energy, 1.5x migration cost |

Table 2 defines the controlled-system parameters; Table 3 defines the five scheduling scenarios. The main comparison uses 100 perturbed 72-h cases generated by varying demand, renewable availability, PUE and workload arrivals while holding structural parameters fixed. Tables 5 and 6 report empirical 5th-95th percentiles across model realizations; principal mean reductions additionally report 2,000-draw bootstrap intervals. These are finite-ensemble robustness summaries, not confidence intervals for a real-world population. One-factor sensitivity experiments retain their original paired design and are identified separately.

The base scaling is a high-penetration AI-hub case: its nominal 20% setting produces a realized rigid data-centre share of 21.10% of system demand. A paired 2-30% nominal penetration scan is therefore reported below; the base-case percentage benefits should not be extrapolated to ordinary low-penetration systems without that qualification.

**Table 4.** Numerical feasibility and service-accounting closure. Maxima are taken across all 5 scenarios and 100 seeds (500 scenario-seed solves).

| Numerical check | Maximum residual | Acceptance criterion | Status |
| --- | --- | --- | --- |
| HiGHS termination | 5 scenarios x 100 seeds optimal | Successful optimal termination | Pass |
| Completed-work balance | 2.96e-12 MWh-eq | <= 1.0e-06 MWh-eq | Pass |
| No premature execution | 2.27e-12 MWh-eq | <= 1.0e-06 MWh-eq | Pass |
| Deadline compliance | 7.96e-13 MWh-eq | <= 1.0e-06 MWh-eq | Pass |
| Site-capacity compliance | 4.26e-14 MW-eq | <= 1.0e-06 MW-eq | Pass |
| Workload-bandwidth compliance | 7.99e-15 MW-eq | <= 1.0e-06 MW-eq | Pass |
| Regional power balance | 1.14e-13 MW | <= 1.0e-06 MW | Pass |
| Generator-ramp compliance | 2.84e-14 MW h-1 | <= 1.0e-06 MW h-1 | Pass |
| Terminal workload backlog | 2.93e-12 MWh-eq | <= 1.0e-06 MWh-eq | Pass |

All 500 scenario-seed linear programs terminate at the HiGHS optimum. Across the full verification set, the largest completed-work residual is 2.96e-12 MWh-equivalent, the largest cumulative deadline shortfall is 7.96e-13 MWh-equivalent, and the maximum regional power-balance residual is 1.14e-13 MW (Table 4). The maxima for site capacity, workload bandwidth, generator ramping and terminal backlog are 4.26e-14, 7.99e-15, 2.84e-14 and 2.93e-12, respectively, in their Table 4 units. Every check is below the predefined 1.0e-06 tolerance, so the document build stops rather than reporting economic or flexibility results if service accounting or balance closure fails.

## 4.2. Scenario-level system performance

Figure 2 shows each flexible scenario's representative 72-h net-load deviation from rigid operation in separate panels, avoiding visual occlusion among five similar trajectories. All scenarios complete exactly the same admitted work, but temporal and joint scheduling move execution out of high-net-load hours and into periods with renewable availability or lower system cost. Joint scheduling additionally relocates work away from the warmest and least efficient site. The constrained case remains responsive, although its reshaping is shallower and less persistent because less workload can be delayed or transferred.

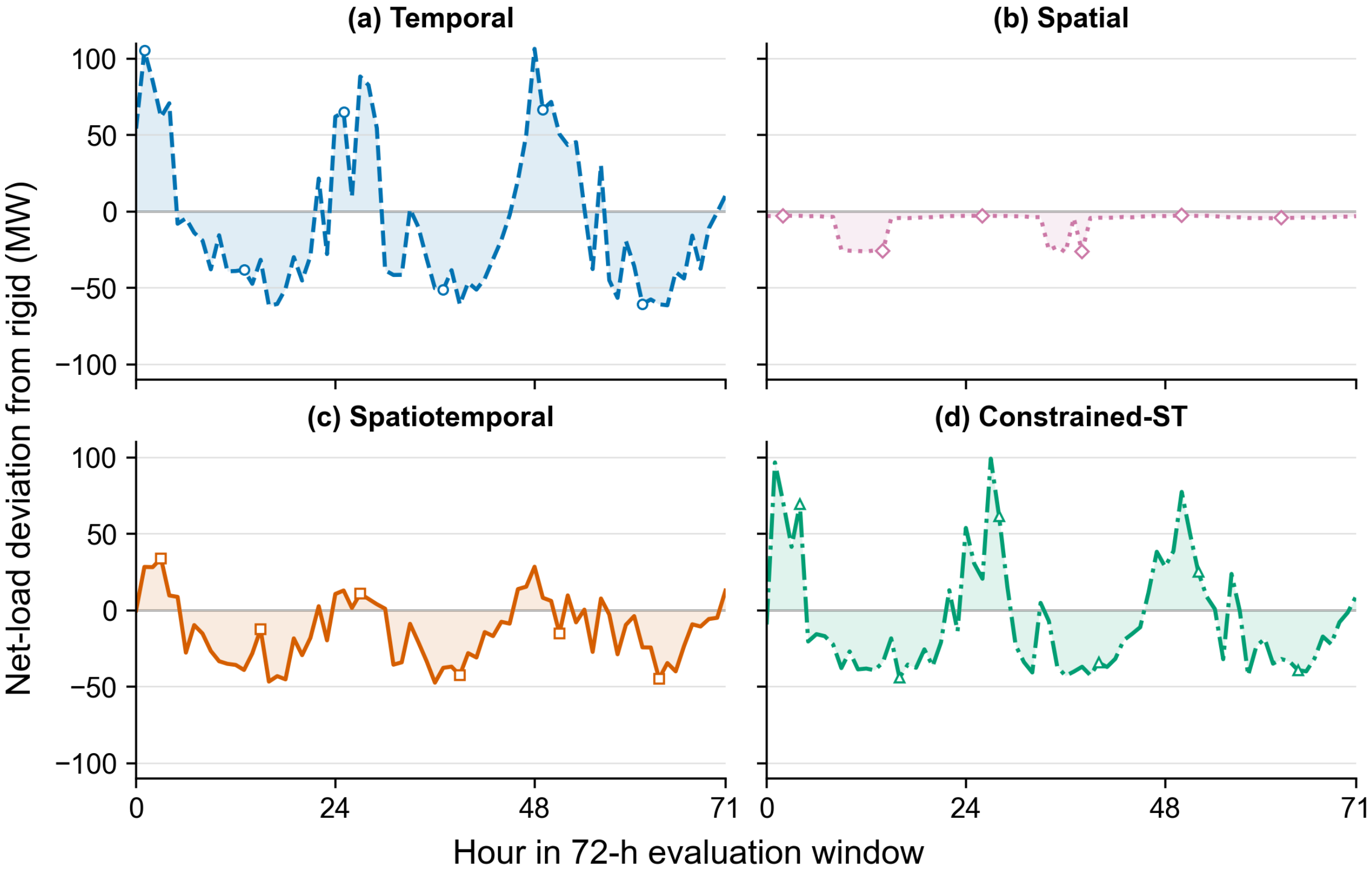

Figure 2. System net-load deviation from rigid operation in the representative 72-h case. Positive values denote load increases and negative values denote load reductions. The central evaluation window is extracted from a 120-h optimization with warm-up and look-ahead buffers.

**Table 5.** Ensemble-mean system outcomes across 100 perturbed 72-h cases. Percentage reductions from rigid operation are shown in parentheses.

| Scenario | Grid operating cost (EUR M) | CO2 (kt) | Curtailment (MWh) | DC energy (GWh) | Peak (MW) | Max ramp (MW h-1) |
| --- | --- | --- | --- | --- | --- | --- |
| Rigid | 1.478 (reference) | 8.021 (reference) | 499.2 (reference) | 7.164 (reference) | 557.6 (reference) | 132.9 (reference) |
| Temporal | 1.434 (-2.93%) | 7.760 (-3.26%) | 240.9 (-52.16%) | 6.974 (-2.65%) | 535.3 (-3.99%) | 101.7 (-22.52%) |

| Scenario | Grid operating cost (EUR M) | $CO_2$ (kt) | Curtailment (MWh) | DC energy (GWh) | Peak (MW) | Max ramp (MW h-1) |
|---|---|---|---|---|---|---|
| Spatial | 1.412 (-4.43%) | 7.822 (-2.48%) | 289.0 (-42.54%) | 6.907 (-3.58%) | 553.7 (-0.69%) | 138.4 (+4.41%) |
| Joint | 1.374 (-7.00%) | 7.533 (-6.09%) | 236.8 (-52.98%) | 6.525 (-8.92%) | 532.0 (-4.58%) | 99.1 (-24.85%) |
| Constrained-ST | 1.418 (-4.04%) | 7.754 (-3.33%) | 238.1 (-52.71%) | 6.963 (-2.81%) | 531.1 (-4.73%) | 104.2 (-20.62%) |

**Table 6.** Cost decomposition for the central 72-h evaluation window. Entries are ensemble means across 100 seeds.

| Cost line (EUR thousand) | Rigid | Temporal | Spatial | Joint | Constrained |
|---|---|---|---|---|---|
| Fuel | 903.74 | 885.21 | 857.54 | 841.12 | 869.23 |
| Carbon | 561.49 | 543.21 | 547.55 | 527.28 | 542.80 |
| Curtailment penalty | 12.48 | 6.02 | 7.22 | 5.92 | 5.95 |
| Grid operating cost | 1477.71 | 1434.44 | 1412.31 | 1374.32 | 1417.98 |
| Migration administration | 0.00 | 0.00 | 1.15 | 1.13 | 0.89 |
| Coordination cost | 1477.71 | 1434.44 | 1413.46 | 1375.45 | 1418.87 |
| Peak proxy | 4.20 | 4.04 | 4.16 | 4.00 | 3.99 |
| Modelled total cost | 1481.91 | 1438.48 | 1417.63 | 1379.45 | 1422.87 |

Table 6 separates every monetary boundary. Cost identities are: physical cost = fuel + carbon; grid operating cost = physical cost + curtailment penalty; coordination cost = grid operating cost + migration administration; and modelled total cost = coordination cost + peak proxy. Component means are additive, whereas their separately calculated empirical 5th and 95th percentiles are marginal summaries and must not be summed. The full 120-h objective reconstruction is reported in Supplementary Note S4.

Table 5 summarizes the absolute outcomes. Across 100 paired realizations, joint scheduling reduces operating cost by 7.00% (bootstrap 95% interval 6.94-7.05%), emissions by 6.09% (6.03-6.16%) and curtailment by 53.0% (51.9-54.2%). The corresponding mean reductions in facility electricity, peak demand and maximum net ramp are 8.92%, 4.58% and 24.8%. Absolute differences and empirical realization ranges remain in Table 5; peak-valley spread changes from 164.2 to 138.0 MW and load factor from 0.847 to 0.871.

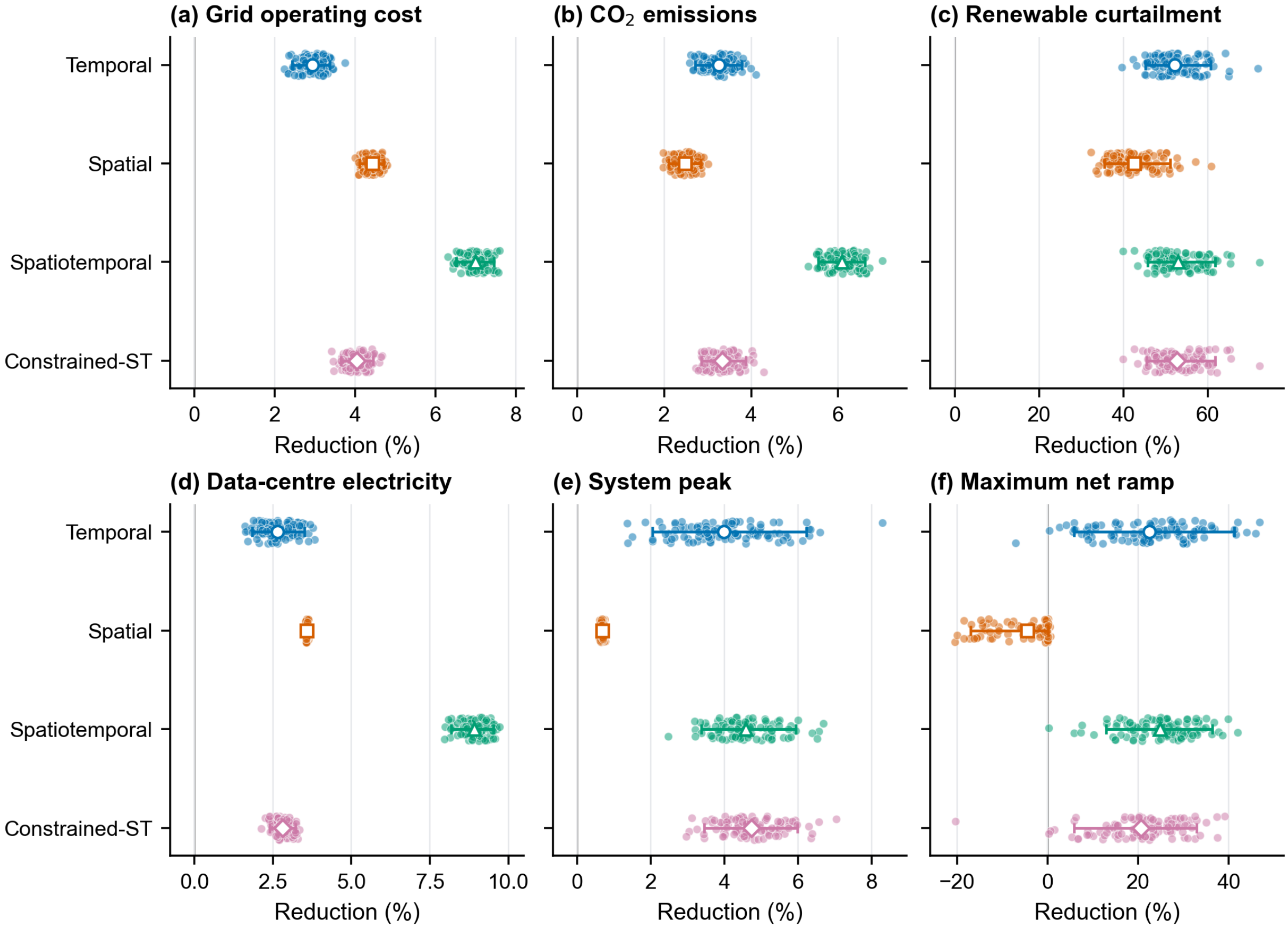

Figure 3. Scenario effects across 100 perturbed cases. Points show means and whiskers show empirical 5th-95th percentiles. Positive values are reductions relative to rigid execution.

Figure 3 shows that the direction of the joint result is robust: all 100 perturbed cases reduce operating cost, emissions, curtailment, data-centre electricity, system peak and maximum net ramp simultaneously. Cost, emissions and facility-electricity effects have 5th-95th percentile ranges of 6.51-7.46%, 5.55-6.62% and 8.17-9.53%, respectively. Peak-valley and ramp effects are more profile-dependent because they are controlled by the coincidence of workload headroom, renewable surplus and the baseline peak hour. This distinction is visible in the spatial-only case: its maximum-ramp reduction is -4.41% on average (5th-95th percentile: -16.95 to +0.08%), so same-hour geographical routing cannot be treated as a dependable ramping product without temporal flexibility.

### 4.3. Complementary roles of temporal and spatial flexibility

Temporal and spatial flexibility provide different system services. Temporal-only scheduling reduces curtailment by 52.2% and maximum ramp by 22.5%, while lowering operating cost by 2.93%. It therefore captures 98.5% of the joint curtailment reduction and 90.6% of the joint maximum-ramp reduction. Spatial-only scheduling changes operating cost by 4.43%, data-centre electricity by 3.58% and peak demand by 0.69%. Relative to the joint result, spatial routing alone realizes 63.3% of the cost saving and 40.2% of the facility-electricity saving.

The joint case is not the arithmetic sum of the restricted cases. A descriptive interaction diagnostic, defined as the joint reduction minus the temporal-only and spatial-only reductions, is +2.69 percentage points for data-centre electricity, +0.35 points for emissions and +6.74 points for maximum ramp. The corresponding interaction for curtailment is -41.72 points. Positive values indicate complementarity under this diagnostic, whereas negative values indicate overlap. This difference-of-reductions diagnostic is descriptive; it is not a unique Shapley or causal attribution.

The mechanism is therefore two-stage. Temporal slack first determines whether work can be aligned with the grid event. Spatial freedom then determines which facility and regional supply stack serve that work. When the two are coordinated, the optimizer can absorb surplus renewable energy at a low-PUE site, avoid unnecessary routing during weak price or carbon differentials, and preserve bandwidth for hours in which location has the greatest marginal value.

## 4.4. Workload routing and facility-energy effects

Figure 4 resolves the joint schedule into cumulative cross-site routes for the representative case. Routing is strongly directional rather than a uniform load-balancing response, reflecting the combination of PUE, renewable availability, generator costs, transmission limits and class-specific eligibility.

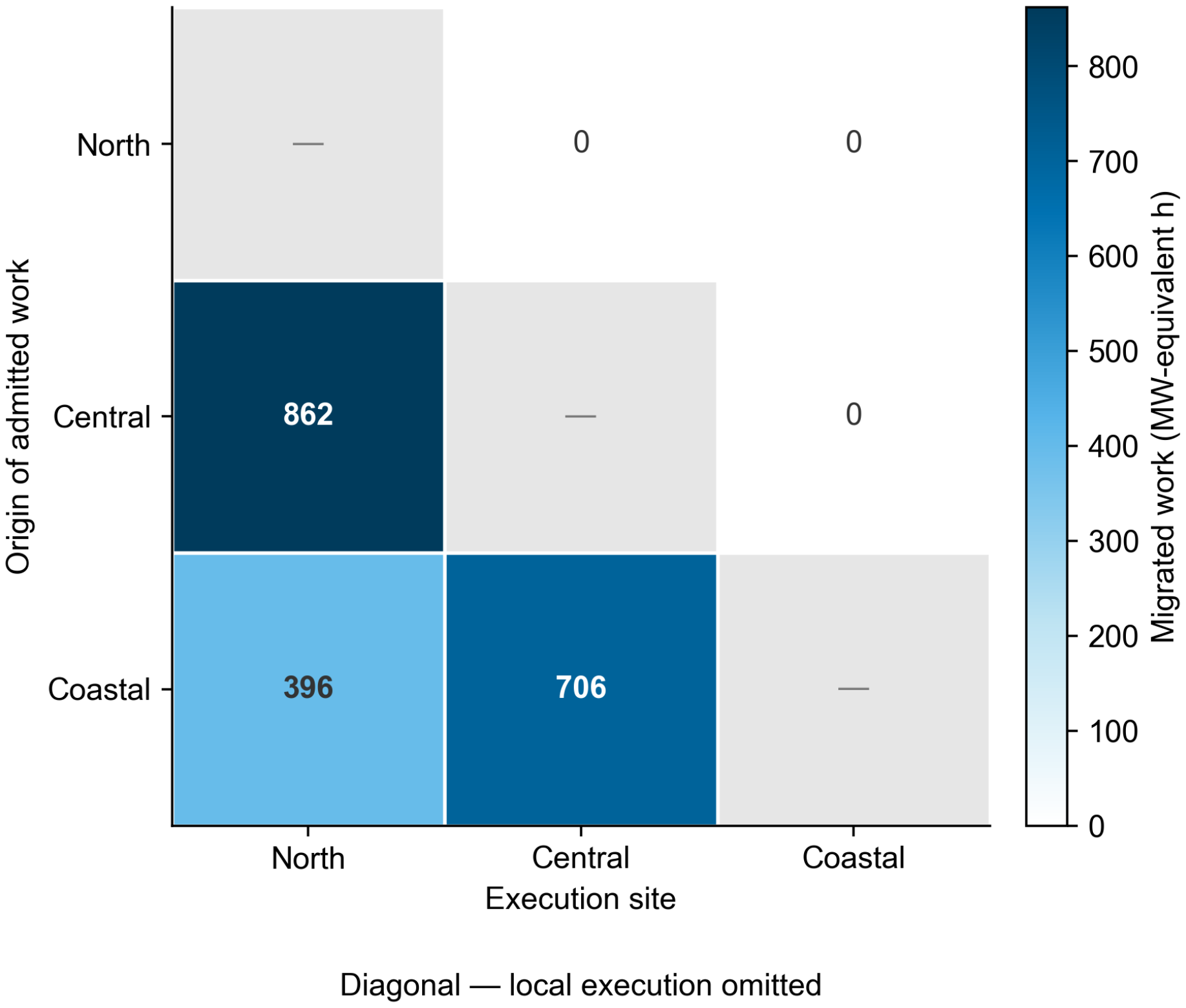

Figure 4. Cumulative inter-site workload routing in the representative joint case. Diagonal local execution is marked not applicable; off-diagonal values show migrated MW-equivalent work-hours.

The representative joint schedule migrates 1,964.1 MWh-equivalent of work: 861.7 MWh-equivalent from Central to North (43.9%); 396.0 MWh-equivalent from Coastal to North (20.2%); 706.4 MWh-equivalent from Coastal to Central (36.0%). The largest receiving site is North, which terminates 64.0% of transferred work; no cross-site work is sent to Coastal. This routing pattern is conditional on the modeled PUE, congestion and marginal-generation conditions and should not be interpreted as a universal site hierarchy.

Network and serialization electricity totals 24.44 MWh in the representative joint schedule, equivalent to 12.4 kWh per MWh-equivalent of migrated work and 0.38% of data-centre electricity over the evaluation window. Spatial-only scheduling migrates 2,046.8 MWh-equivalent in the same case, compared with 1,964.1 MWh-equivalent under joint scheduling; the ensemble means are 2,055.2 and 1,978.8 MWh-equivalent, respectively. The joint-minus-spatial migration difference is -3.7% relative to the spatial-only ensemble mean. Temporal choice can substitute for physical transfer and concentrate migration on routes and hours with higher modeled value.

## 4.5. Directional and duration-dependent flexibility

The schedule-derived duration curve in Figure 5 rejects a single battery-like power rating. Mean upward flexibility is 51.6 MW for one hour, 41.3 MW for four hours, 30.3 MW for eight hours, 24.7 MW for 12 hours and 14.4 MW for 24 hours. Relative to the one-hour value, the corresponding retention is 80.0%, 58.8%, 47.8% and 27.8% at 4, 8, 12 and 24 hours. Mean downward flexibility is 44.2 MW at one hour, 28.3 MW at four hours, 15.1 MW at eight hours and 8.0 MW at 12 hours; it first reaches zero at 20 hours. The stronger downward decay follows from finite site headroom and the limited stock of already-admitted work that can be accelerated.

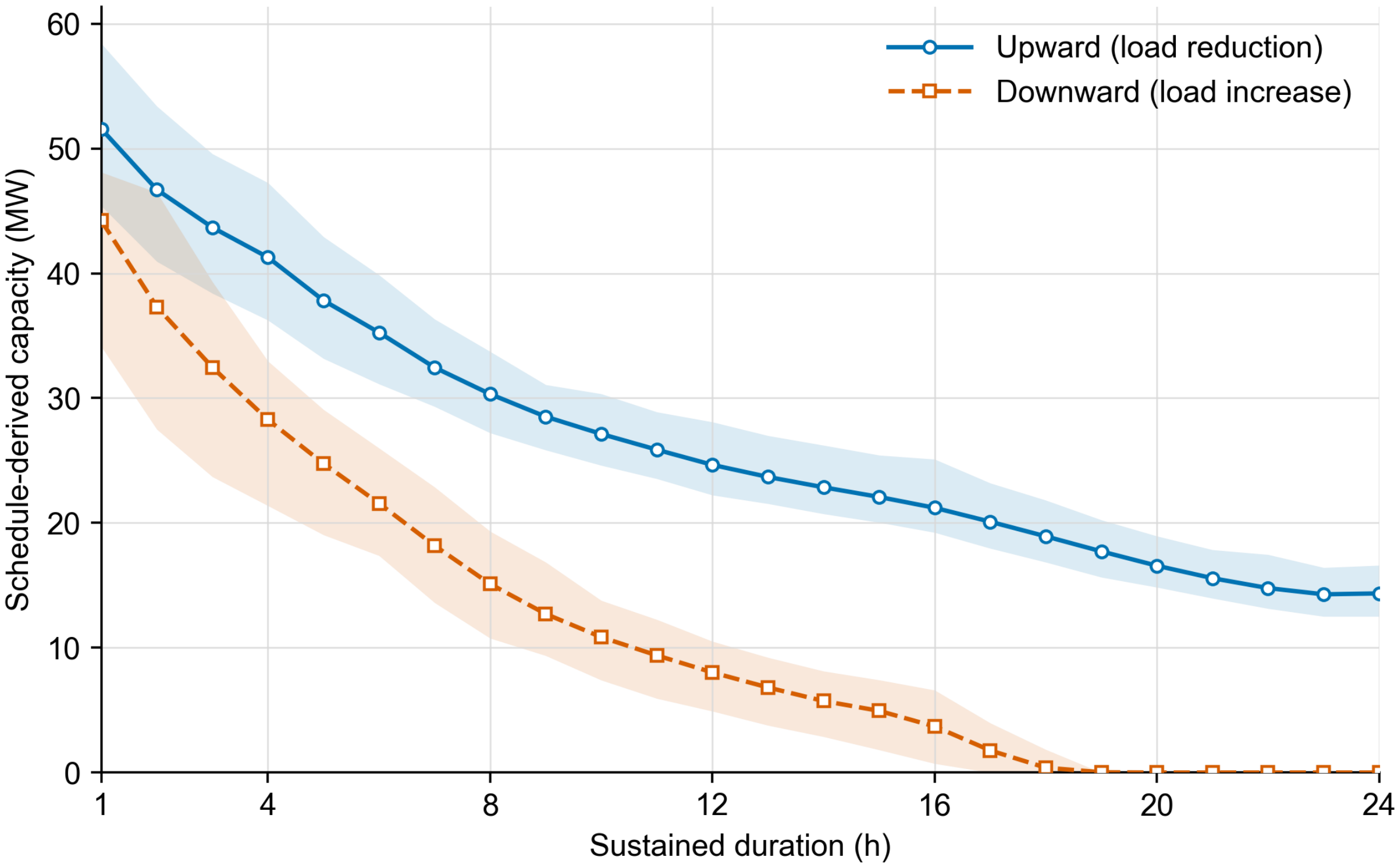

Figure 5. Realized service-duration profile for joint scheduling. Lines show means across 100 perturbed cases and bands show empirical 5th-95th percentiles. This is an ex-post dispatch profile, not a pre-committed reserve guarantee.

The ensemble bands also show that duration matters for accreditation. The 24-h upward value remains positive in every case (5th-95th percentile: 12.5-16.6 MW), whereas no 24-h downward service is observed. Recovery is embedded in the cumulative deadline constraints: load reduction creates service debt that must be repaid before the relevant completion limits, and load increase consumes future acceleration headroom. A credible market offer must therefore specify direction, duration, recovery window and baseline admission state; ignoring recovery would double-count the same workload inventory across consecutive products.

## 4.6. Sensitivity and stress tests

The sensitivity results support three mechanisms rather than a catalogue of endpoints. First, temporal slack and spatial bandwidth are substitutable access constraints: extending deadlines from 1/3/6 h to 8/24/48 h changes cost reduction from 5.17% to 8.53%, while raising bandwidth from 0.2 to 1.0 times its base value changes migrated work by +261%. Second, migration energy changes the preferred mix of local delay and transfer rather than eliminating flexibility; the zero-to-eightfold sweep changes cost saving from 7.27% to 5.91%. Third, the combined 2/6/12-h, 55%-bandwidth stress case retains a mean 4.04% cost reduction across 100 realizations. Full one-factor endpoints and empirical ranges are moved to Supplementary Note S5.

Objective ablation and penetration tests bound interpretation. With carbon, curtailment and peak coefficients removed, fuel cost, emissions and curtailment still change by 9.13%, 2.60% and 53.5%, showing that reported effects are not created solely by their explicit penalties. The nominal 2-30% data-centre scan shows saturation rather than linear scaling; realized rigid demand shares and paired outputs are reported in Supplementary Tables S14-S15 and summarized in Figure 6.

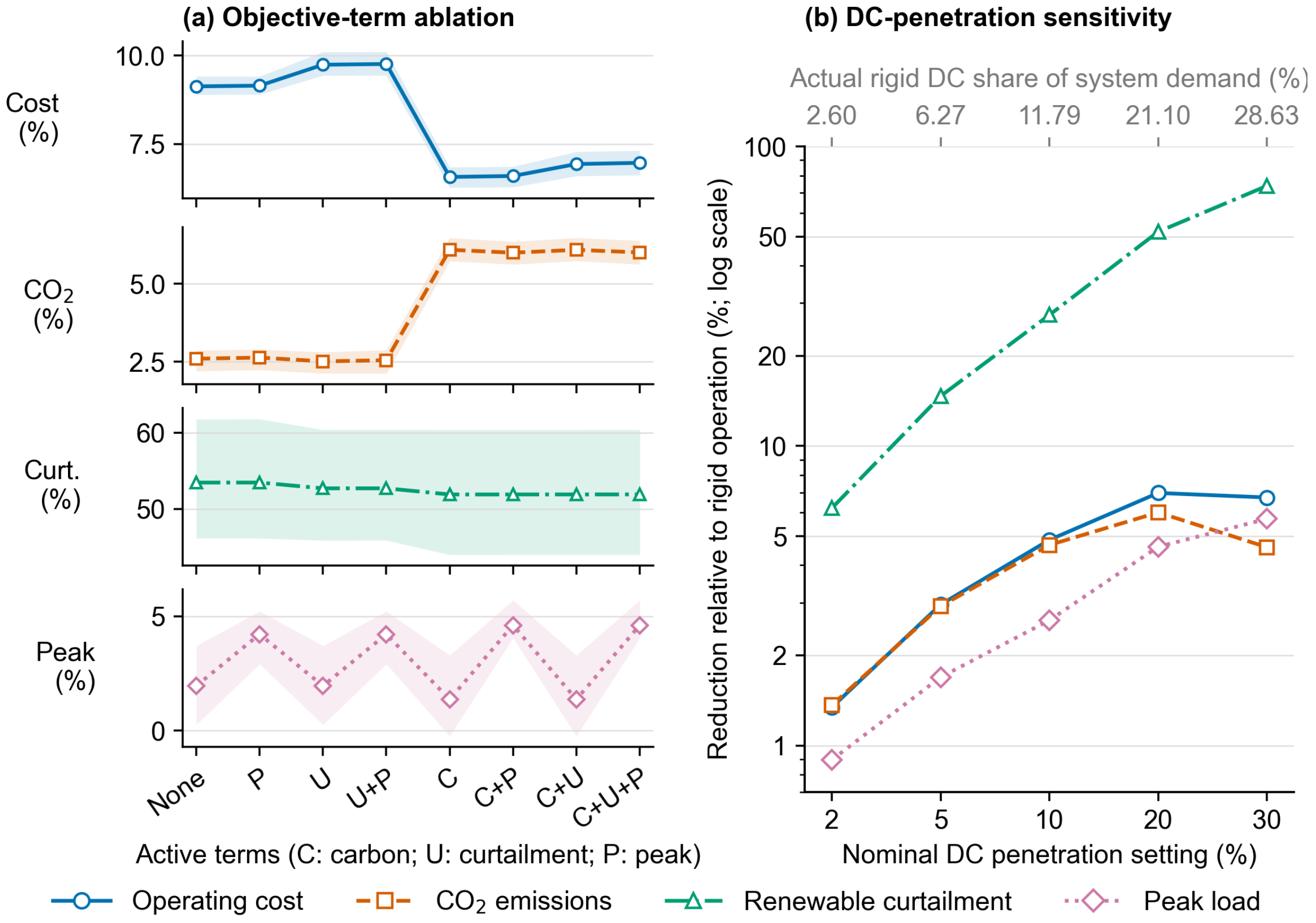

Figure 6. Paired sensitivity experiments across the original ten sensitivity seeds: (a) objective-function ablation and (b) nominal data-centre penetration. These designs are separate from the 100-seed principal ensemble; complete values are reported in Supplementary Tables S14-S15.

## 5. Trace-informed external validation

### 5.1. Public data, mapping and evidence boundary

The external layer replays the public Alibaba GPU-cluster trace associated with Weng et al. [34] and hourly day-ahead load, photovoltaic and wind profiles from the RTS-GMLC test system [35]. After deterministic cleaning, 8,151 task rows spanning 3,585 trace hours remain. Resource requests are converted to GPU-equivalent service, mapped reproducibly to three regions using a seeded SHA-256 rule and expanded to a 240-MW mean IT fleet with 12 phase replicas. The grid profiles retain the RTS three-region calendar and are scaled to 55% gross renewable penetration.

This layer is trace-informed external validation, not operator or field validation. The Alibaba data contain resource requests, QoS labels, pod states and timestamps, but not measured electricity, contractual deadlines, facility geography or scheduler counterfactuals. Region, power and deadline mappings are therefore declared modelling assumptions. One zero-duration Best-Effort Pending record is excluded, leaving 8,151 valid rows. The annual construction is sampled by 52 stress-stratified, mutually non-overlapping 120-h windows; each contains 24 h of warm-up, 72 h of evaluation and a 24-h completion tail, and workload and grid clocks are aligned. Figure 7 summarizes service eligibility, runtime and arrival heterogeneity.

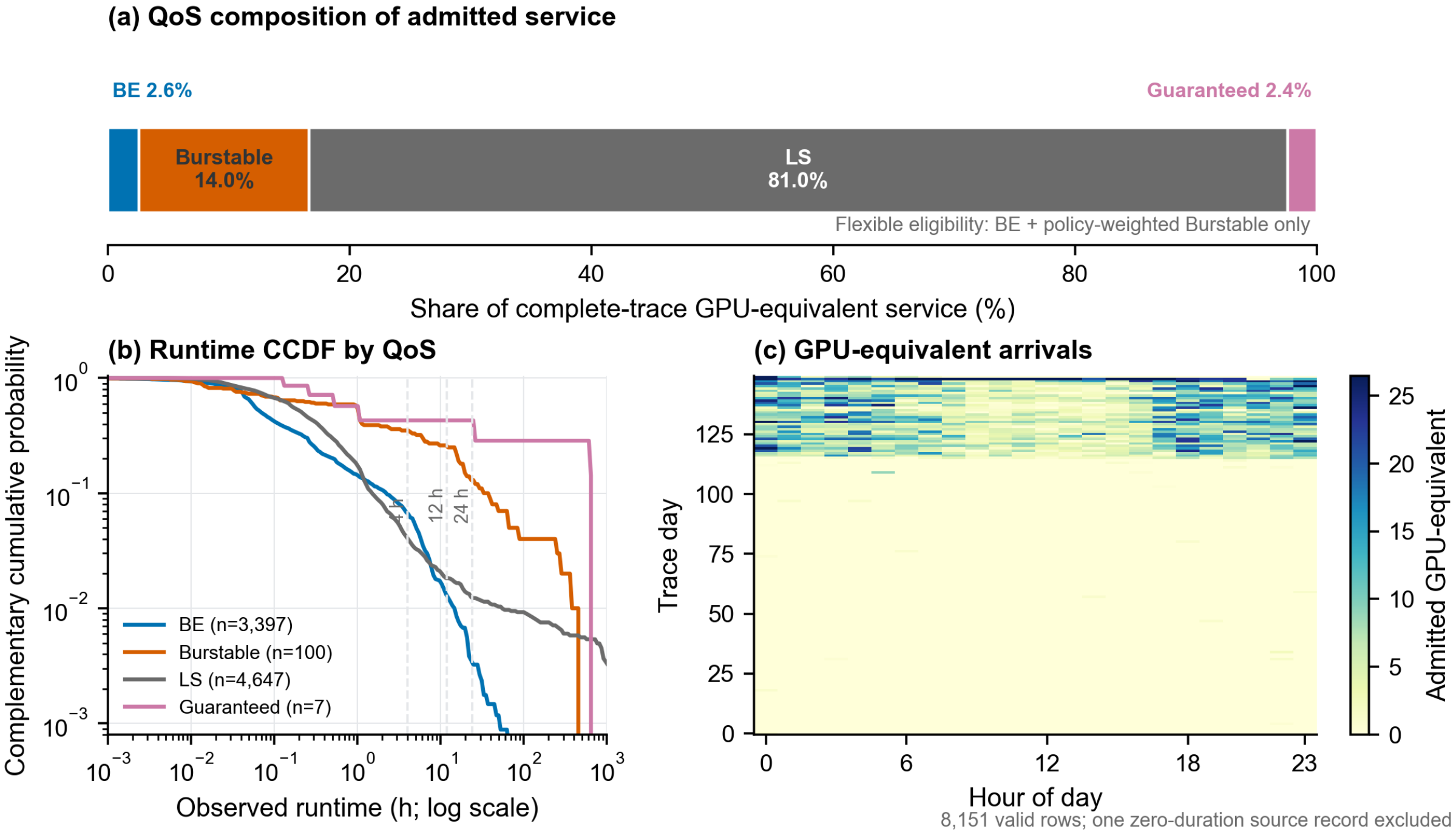

Figure 7. Trace-derived eligibility and temporal heterogeneity after deterministic cleaning: (a) QoS service composition, (b) runtime survival and quantiles, and (c) arrival intensity. The 8,151 valid rows are replayed in 52 aligned, non-overlapping RTS-GMLC windows; pairing is a declared design rather than observed co-location.

## 5.2. QoS eligibility and ex-ante availability

Flexibility eligibility uses QoS only. Best-effort work receives full flexible credit; Burstable work receives 0, 0.5 or 1.0 credit under the strict, central and broad policies; other QoS classes receive none. Pod completion state is not an eligibility signal: a Succeeded label indicates that execution ended, not that the job could have been delayed. Raw flexible-service share is calculated from complete creation-to-deletion service-hours before any 72-h dispatch cap, preventing the study window from inflating the denominator or numerator.

Availability is fixed from grid conditions before the optimized response is observed. For each duration, the upward mask selects high rigid-net-load intervals and the downward mask selects renewable-surplus intervals; the two directions are evaluated separately. A post-hoc best-response event is retained only as a selection-bias diagnostic and is never used for accreditation. These rules remove the circular practice of defining availability from the response that is later offered as evidence of capacity.

**Table 7.** QoS-policy sensitivity in the fixed 12-window eligibility diagnostic. Entries are means with empirical 5th-95th percentiles in parentheses; negative reductions indicate increases. The 52-window central-policy robustness estimate is reported in the text and Supplementary Information.

| QoS policy | Raw flexible share (%) | Objective reduction (%) | Emissions reduction (%) | Curtailment reduction (%) | Facility-energy reduction (%) |
| --- | --- | --- | --- | --- | --- |
| Strict | 2.58 | 0.24 (0.07-0.42) | 0.16 (0.00-0.36) | 5.2 (0.4-14.7) | -0.10 (-0.51-0.27) |
| Central | 9.61 | 0.75 (0.15-1.13) | 0.48 (0.01-1.08) | 19.2 (1.1-63.8) | -0.26 (-1.39-0.89) |
| Broad | 16.63 | 1.11 (0.17-1.75) | 0.72 (0.01-1.65) | 25.1 (1.6-77.8) | -0.08 (-1.95-2.10) |

Table 7 isolates how the QoS eligibility rule changes outcomes while holding its original 12-window design fixed; it is not the sampling basis for the central robustness claim. Under the central rule, the raw flexible-service share is 9.61%. Across the expanded 52-window replay, joint scheduling reduces the operating objective by 0.85% (bootstrap 95% interval 0.71-0.99%), emissions by 0.60% (0.46-0.74%) and curtailment by 19.0% (12.6-26.0%). Facility-energy reduction is -0.09%, with a 95% interval of -0.39 to +0.22%; because this interval crosses zero, the data do not establish a directional facility-energy effect.

### 5.3. Capacity accreditation, recovery and numerical closure

**Table 8.** Empirical accreditation across 52 non-overlapping windows under ex-ante, direction-specific event masks. Bootstrap intervals quantify finite-window sensitivity and are not probabilistic reliability guarantees.

| Duration (h) | Upward 90% capacity [95% interval] (MW) | Downward 50% capacity [95% interval] (MW) | Down event available (%) | Downward 90% (MW) |
| --- | --- | --- | --- | --- |
| 1 | 14.69 [11.47, 17.36] | 154.97 [0.00, 262.57] | 57.7 | 0.00 |
| 2 | 10.94 [7.66, 15.01] | 48.86 [0.00, 131.23] | 51.9 | 0.00 |
| 4 | 9.08 [4.63, 11.30] | 0.00 [0.00, 45.67] | 44.2 | 0.00 |
| 8 | 7.44 [5.44, 9.17] | 0.00 [0.00, 18.27] | 40.4 | 0.00 |
| 12 | 5.47 [4.53, 7.47] | 0.00 [0.00, 0.00] | 26.9 | 0.00 |
| 24 | 4.53 [2.93, 5.32] | 0.00 [0.00, 0.00] | 0.0 | 0.00 |

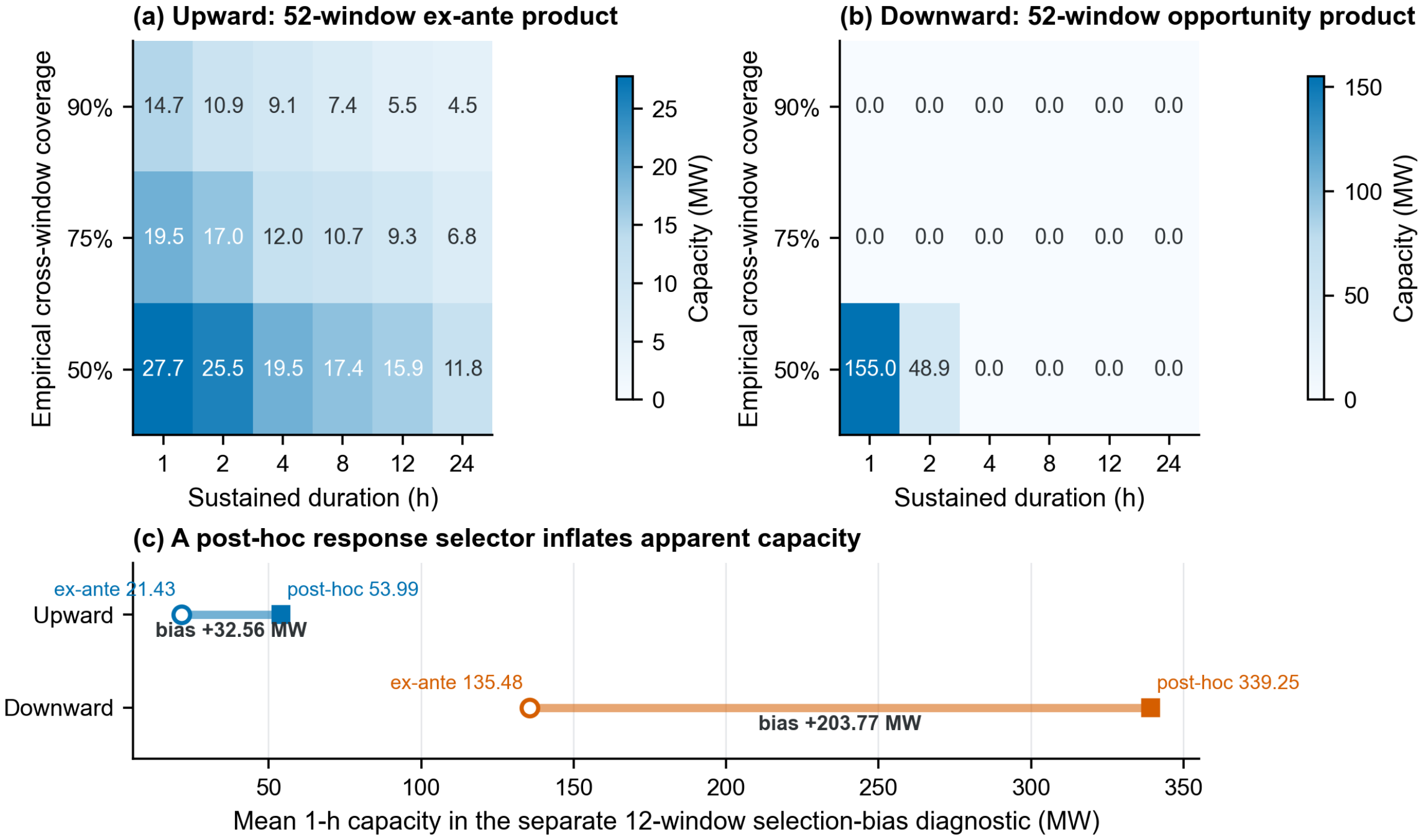

Figure 8. Capacity accreditation and selection bias. Panels (a-b) show ex-ante 52-window capacity by direction, duration and empirical coverage. Panel (c) is a separate 12-window diagnostic showing the inflation caused by selecting an event after observing response. Bootstrap intervals for panels (a-b) are reported in Table 8.

Table 8 and Figure 8 show a strong directional asymmetry. At 90% coverage, upward capacity declines monotonically from 14.69 MW at 1 h to 4.53 MW at 24 h, whereas downward capacity is zero at every tested duration. The downward result does not mean that load increase is physically small: a 1-h renewable-surplus event exists in only 57.7% of windows, but its conditional positive median is 324.21 MW. Consequently, the 50%-coverage estimate is 154.97 MW while the 90%-coverage value is zero. Downward response is therefore a large but intermittent opportunity product, not firm capacity. The small duration non-monotonicities seen in the earlier 12-window surface disappear after expansion to 52 windows; they were finite-window lower-quantile artifacts with overlapping bootstrap intervals, not evidence of increasing stored energy.

The separate post-hoc diagnostic remains intentionally visible: choosing an event after observing response inflates mean 1-h apparent capacity by 32.56 MW upward and 203.77 MW downward. Such a selector is excluded from accreditation. All 52 expanded windows close electricity balance, service accounting and inequalities with maximum residuals 1.36e-12, 1.82e-12 and 2.96e-12, respectively; full-horizon shed is 0.0 MWh. The trace-informed objective comprises fuel, carbon, curtailment penalty, migration administration and shed, without the controlled layer's peak proxy; with zero shed it is closest in boundary to controlled-layer coordination cost. Shared and layer-specific parameters are reconciled in Supplementary Note S3.

## 5.4. Why battery abstractions fail

**Table 9.** Selected commitment-replay results. The detailed deadline-aware comparator omits grid constraints and is therefore an upper bound on full deliverability; reported failures are conservative.

| Layer | Abstraction | Product | Claimed / detailed (MW) | Capacity excess (MW) | Failed delivery (%) | Deadline shortfall (MWh-eq) | Energy drift (%) |
| --- | --- | --- | --- | --- | --- | --- | --- |
| Controlled | Scalar queue | Up, 12 h | 49.02 / 42.38 | 6.65 | 13.6 | 74.4 | 0.17 |
| Controlled | SoC virtual battery | Up, 12 h | 49.02 / 42.38 | 6.65 | 13.6 | 345.0 | 6.53 |
| Trace-informed | Scalar queue | Up, 24 h | 9.25 / 9.07 | 0.51 | 5.6 | 54.5 | 0.14 |
| Trace-informed | SoC virtual battery | Up, 24 h | 9.25 / 9.07 | 0.51 | 5.6 | 197.3 | 6.77 |

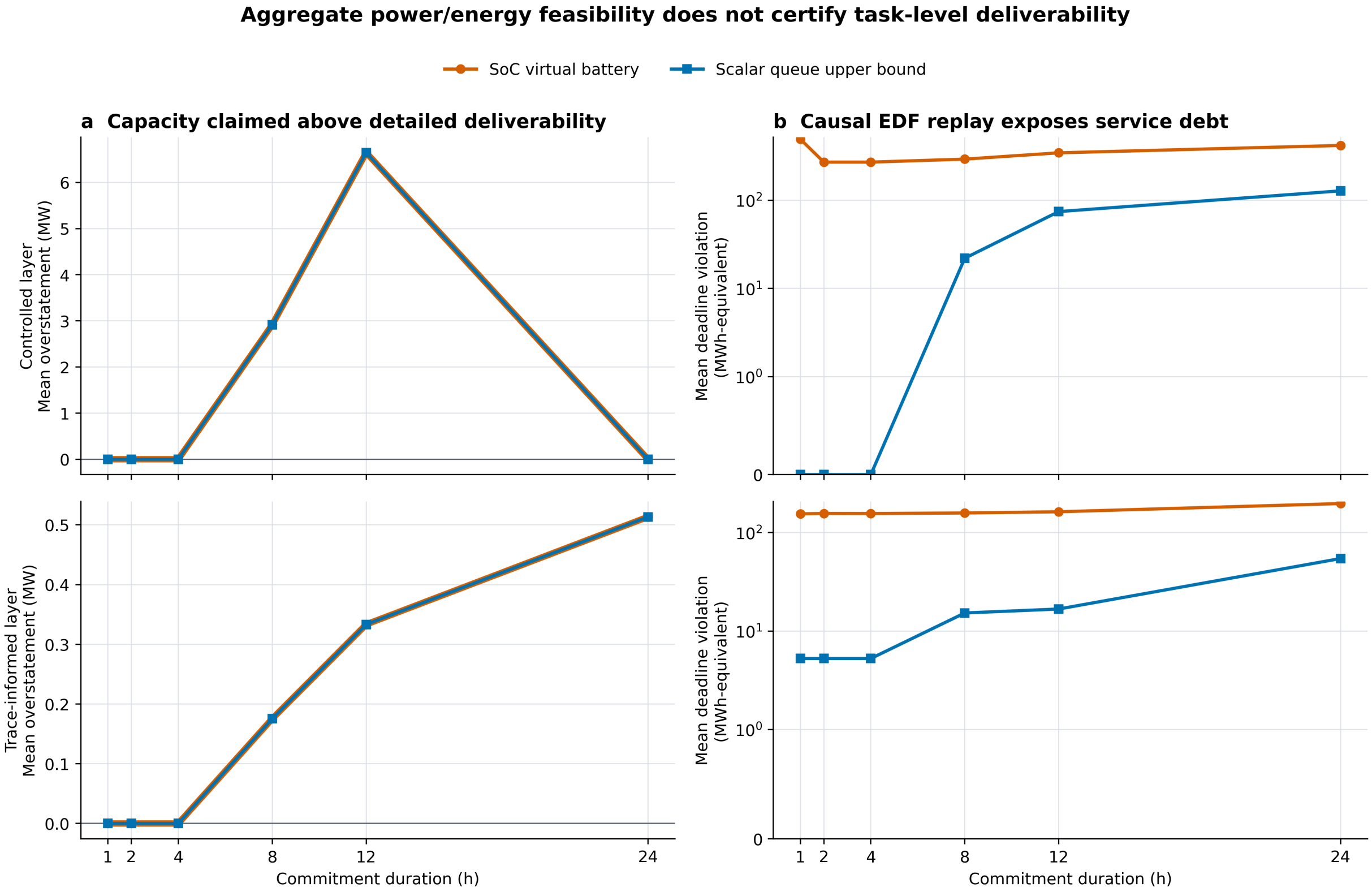

Figure 9. Aggregate power-energy feasibility does not certify task-level deliverability. Capacity claimed above the detailed comparator appears at longer commitments, while causal earliest-deadline-first replay exposes deadline violations even when capacity overstatement is zero. The upper and lower rows show the controlled and trace-informed audits, respectively.

Table 9 and Figure 9 directly test the paper's central conceptual claim. In the controlled 12-h upward product, both abstractions claim 49.02 MW against a detailed upper-bound deliverability of 42.38 MW: mean overstatement is 6.65 MW and 13.6% of committed energy is nondeliverable. The scalar queue reduces but does not eliminate deadline error because aggregate backlog discards age and class composition. The SoC model is worse: its mean deadline violation is 345.0 MWh-equivalent and its mean absolute energy-account drift is 6.53%.

In the trace-informed 24-h product, capacity overstatement is smaller (0.51 MW) but both abstractions still miss cumulative deadlines; zero or small MW overstatement is therefore not a certificate of service feasibility.

# 6. Discussion

## 6.1. Scientific interpretation of computing as storage

The phrase 'computing as storage' should be retained only as a grid-interface analogy. The resource does not store joules; it stores the option to change when and where electricity is consumed while preserving a service obligation. Exogenous arrivals are inventory inflow, not controllable charging; deadline compliance must be enforced through cumulative service constraints, not inferred from a queue cap; and cumulative virtual energy can drift when scheduling changes facility efficiency. Table 10 turns these conceptual objections into falsifiable tests: both aggregate abstractions can satisfy their own power-energy bounds while causal replay misses task deadlines.

This interpretation also clarifies why spatial migration can produce an energy-efficiency benefit in addition to a timing benefit. Moving work from a high-PUE to a low-PUE site changes total facility electricity even when the amount of computation is conserved. A battery-equivalent model that forces zero net energy over the horizon would incorrectly remove this mechanism or hide it as an efficiency parameter. Conversely, migration energy and duplicate execution can make scheduled electricity exceed the baseline. The correct invariant is completed service, not electrical energy.

## 6.2. Implications for markets and system operation

A data-centre flexibility product should be specified by at least five attributes: direction, magnitude, duration, location and recovery. Upward and downward products should be separated because their availability and duration curves differ materially. Capacity accreditation should be based on pre-event deadline and headroom states, not on the best deviation observed after dispatch. Location matters because migration can relieve or worsen transmission constraints, and emissions settlement should use dispatch-consistent marginal effects rather than average grid intensity [24,25,30]. Empirical coverage in this paper is a performance statistic, not ELCC or a capacity-market qualification [42-46].

Baseline design is equally important. The rigid arrival-hour baseline is transparent for methodological comparison but may not represent business-as-usual cloud scheduling. A market baseline should be estimated from pre-event admissions, scheduler state and facility telemetry, tested for predictive error, and audited against inflation [36-41]. Hourly carbon-free procurement can create useful temporal and locational signals [58,59], but accounting claims still require system-aware counterfactuals rather than assuming that every shifted megawatt is additional clean supply.

For data-centre operators, the model identifies the information interface needed between an energy management system and a workload scheduler: admitted work by deadline class, eligible sites, service capacity, dynamic PUE or power curves, network headroom and transfer energy. Operators do not need to expose customer-level job content to the grid. They can aggregate these variables into a feasible direction-duration-recovery offer and retain application-level scheduling internally.

### 6.3. What the two evidence layers establish

The controlled layer isolates mechanisms under explicit synthetic assumptions; the trace-informed layer tests the accounting framework with a lower QoS-derived flexible share, measured task durations, annual grid profiles, ex-ante direction-specific masks and recovery baselines. Their magnitudes should not be pooled. Controlled-layer operating-cost reduction is 7.00%, whereas the trace-informed objective reduction is 0.85%; the latter's facility-energy interval crosses zero and its downward 90%-coverage capacity is zero. These differences show that value is conditional on admissible service stock and cannot be certified from an ex-post best response.

The public replay still does not constitute a calibrated forecast for any jurisdiction. Numerical capacity depends on facility meters, site geography, contractual deadlines, hardware compatibility, system topology, market rules and forecast error that are not present together in either public dataset. Operational validation should next combine multi-year workload and facility telemetry, rolling-horizon dispatch under uncertainty, counterfactual comparison against observed grid conditions and pilot settlement of direction-duration-recovery bids. The formulation supplies the invariant accounting layer for those studies: admitted work is conserved, deadlines are explicit, electricity follows facility physics and grid value is measured against a declared baseline.

### 6.4. Limitations and next steps

First, both power-system constructions are benchmarks rather than operating jurisdictions. Although 100 controlled realizations and 52 trace-informed windows reduce dependence on a single profile, neither layer combines operator workload, metered facility power and observed grid dispatch. Second, the power model uses a linear transport network and continuous generation blocks; unit commitment, losses, reserves and distribution constraints could alter marginal effects. Third, facility power is linear in executed work and PUE, while Alibaba resource requests are mapped to power rather than measured electrically. Fourth, deadline classes are inferred from runtime and do not represent contractual deadlines, precedence, checkpoint time, accelerator compatibility, data replication, privacy or failure risk. Fifth, optimization assumes perfect forecasts. The bootstrap intervals quantify finite-sample sensitivity, not population uncertainty or chance-constrained reliability.

These limitations are extensions rather than contradictions of the core formulation. Cumulative deadline constraints can be embedded in stochastic programming, model-predictive control or unit commitment; nonlinear power curves can be piecewise linearized; and privacy or software compatibility can be represented by eligibility sets. The essential modeling discipline remains: conserve service obligations, calculate electricity through facility physics, and measure grid value against an explicit baseline.

## 7. Conclusions

Migratable computing can provide grid flexibility, but it is service debt rather than stored electricity. Across 100 controlled realizations, joint scheduling reduces operating cost by 7.00%, emissions by 6.09% and curtailment by 53.0%. Across 52 trace-informed windows, the objective and curtailment fall by 0.85% and 19.0%, while the facility-energy interval crosses zero. These layer-specific magnitudes should not be pooled.

At 90% empirical coverage, ex-ante upward capacity is 14.69 MW for 1 h and 4.53 MW for 24 h, whereas downward capacity is zero. Post-hoc event selection would inflate apparent 1-h capacity by 32.56 MW upward and 203.77 MW downward. The abstraction audit further shows that aggregate power-energy feasibility does not guarantee task-level deliverability. Computing flexibility should therefore be accredited as a direction-duration-location-baseline-recovery service; a single battery-like MW/MWh rating is neither physically faithful nor operationally defensible.

## Declaration of competing interest

The author declares no known competing financial interests or personal relationships that could have appeared to influence the work reported in this paper.

## Data and code availability

The controlled analysis uses fully specified synthetic test data. Trace-informed validation uses the public Alibaba GPU trace and RTS-GMLC day-ahead profiles; exact source URLs, file hashes, cleaning rules and licences are included in the Supplementary Information. The submission package supplies the complete source, invariant tests, derived result tables, figure scripts and a validated robustness-extension archive. A permanent repository DOI may be added by the author when the archive is deposited.

## Acknowledgements

This work was supported by the General Program of the National Natural Science Foundation of China under Grant [72472013], the Humanities and Social Sciences Research Planning Fund of the Ministry of Education of China [24YJA790020], the AI4S Exploration Program of Beijing University of Posts and Telecommunications under Grant [2025AI4S13], and the Beijing Natural Science Foundation [L257012].

## Declaration of generative AI and AI-assisted technologies in the manuscript preparation process

AI was used to assist code review, reference and DOI checking, English-language editing. Generative image assistance was used only for the non-evidentiary physical-equipment icon artwork in Figure 1; its layout, labels and scientific relationships were authored and verified against the model. All empirical plots were generated deterministically from frozen result tables and were not altered with generative AI. The author reviewed and edited all assisted output, independently verified the reported results and references, and takes full responsibility for the final content.